\documentclass[conference]{IEEEtran}
\IEEEoverridecommandlockouts

\usepackage{amsmath,amssymb,amsfonts,amsthm}
\usepackage{graphicx}
\usepackage{booktabs}
\usepackage{cite}
\usepackage{microtype}
\usepackage[unicode]{hyperref}

\hypersetup{
    pdftitle={Exact Optimal Additive Masks for Binary Maximal α-Leakage Under an L1 Budget},
    pdfauthor={Joonas Pääkkönen}
}

\newtheorem{theorem}{Theorem}
\newtheorem{proposition}{Proposition}

\newtheorem{remark}{Remark}

\newcommand{\R}{\mathbb{R}}
\newcommand{\Z}{\mathbb{Z}}
\newcommand{\E}{\mathbb{E}}
\newcommand{\PP}{\mathbb{P}}
\newcommand{\cL}{\mathcal{L}}
\newcommand{\ct}{\tilde{c}}

\begin{document}

\title{Exact Optimal Additive Masks for Binary Maximal $\alpha$-Leakage Under an $L_1$ Budget}

\author{\IEEEauthorblockN{Joonas P\"a\"akk\"onen}
\IEEEauthorblockA{School of Information and Engineering, Dalarna University, Sweden\\
\texttt{jpa@du.se}}}

\maketitle

\begin{abstract}
We determine the exact additive noise law $N$ on $\R$ minimizing maximal $\alpha$-leakage $\cL_\alpha^{\max}(X \to X + N)$ for a binary secret $X \in \{0, \ell\}$ under an $L_1$ budget $\E[|N|] \le c$ for every $\alpha \in (1, \infty)$. First, coset disintegration collapses optimization over all laws on $\R$ onto the symmetric integer lattice $\ell\Z$, strictly beating half-integer and non-integer laws. Second, the unique minimizer satisfies a first-order backward KKT recurrence and has compact support $\{-M,\dots,M\}\ell$ for all finite $\alpha > 1$ and $c > 0$, with exact $3$-to-$5$-point threshold $\ct_1(\alpha)$ including $\ct_1(2) = 2(10-\sqrt{7})/31$. Third, as $\alpha \to \infty$, optimal masks converge subsequentially to maximal-leakage-optimal integer masks; as $\ct = c/\ell \to \infty$, rescaled square-root mass converges strongly in $H^1(\R)$ to the Airy-squared law $f_{\mathrm{Ai}}$ ($J(f_{\mathrm{Ai}}) = \frac{16}{27}|a_1'|^3$), giving $\lim_{\ct\to\infty}\ct^2\cL_\alpha^{\max} = \frac{\alpha}{8}J(f_{\mathrm{Ai}})$ (nats) and $\lim_{\ct\to\infty} M(\alpha,\ct)/\ct^3 = \frac{4(1 - 2^{-1/\alpha})}{(\alpha - 1)J(f_{\mathrm{Ai}})}$.
\end{abstract}


\section{Introduction}

In privacy-preserving data release, an additive noise mechanism perturbs a secret $X$ into $Y = X + N$ under a utility constraint such as an $L_1$ moment budget $\E[|N|] \le c$. While classical information theory fixes the noise channel and optimizes the input law, the privacy--utility problem inverts this paradigm: fix the secret structure and design the noise law $P_N$ itself to minimize operational leakage.

Maximal $\alpha$-leakage~\cite{liao2019tunable}, which equals the order-$\alpha$ Sibson channel capacity~\cite{sibson1969information}, provides a tunable family of operational privacy measures interpolating between Shannon mutual information ($\alpha \to 1^+$) and maximal leakage ($\alpha \to \infty$)~\cite{issa2020operational}. At the $\alpha = \infty$ endpoint, P\"a\"akk\"onen~\cite{paakkonen2027hartley} shows that uniform noise $U[-2c, 2c]$ minimizes maximal leakage for a continuous secret $X \in [0, \ell]$ with multiplicative leakage $1 + \ell/(4c)$, whereas for a binary secret $X \in \{0, \ell\}$, the $\alpha = \infty$ lattice endpoint is precisely the integer one-guess vulnerability problem solved in~\cite{paakkonen2026integer}; by~\cite[Thm.~5]{paakkonen2026integer}, its optimal value matches $1 + \ell/(4c)$ at budgets $\ct \in \frac{1}{2}\Z$ and is strictly smaller otherwise. In the opposite high-privacy (small-sensitivity) regime, minimizing divergence-based leakage reduces formally to minimizing Fisher information $J(f_N)$ (a general variational framework developed in~\cite{huber1981robust}); under $\E[|N|] \le c$, Ernst~\cite{ernst2017minimizing} and Alghamdi et al.~\cite{alghamdi2023schrodinger} established that the unique continuum minimizer is the Airy-squared density $f_{\mathrm{Ai}}$, whose Fisher information evaluates to $J(f_{\mathrm{Ai}}) = \frac{16}{27}|a_1'|^3$.

Closest to our work is Alghamdi et al.~\cite{alghamdi2023schrodinger}, whose Airy-type Schr\"odinger mechanism arises in the regime of many compositions with vanishing sensitivity under an $L_1$ cost; Gilani et al.~\cite{gilani2025optimizing} numerically optimize noise for R\'enyi differential privacy under a cost constraint. By contrast, we obtain an exact, non-asymptotic optimum for a single release of a binary secret $X \in \{0, \ell\}$ over all probability laws on $\R$, for every $\alpha \in (1, \infty)$ and every finite budget $c > 0$, recovering the Airy-squared law of~\cite{ernst2017minimizing,alghamdi2023schrodinger} as a consequence in the $\ct \to \infty$ limit. Likewise, while the $\alpha = \infty$ lattice endpoint reduces to~\cite{paakkonen2026integer}, the lattice collapse from all laws on $\R$, the finite-$\alpha$ uniqueness and KKT recurrence, the compact-support characterization, and the $\ct \to \infty$ asymptotics are new.

Our main contributions for $X \in \{0, \ell\}$ under $\E[|N|] \le c$ are:
\begin{itemize}
    \item \textbf{Lattice collapse from $\R$ to $\ell\Z$:} Any continuous, discrete, or mixed noise law on $\R$ is strictly dominated (or matched) by a unique symmetric discrete mask on $\ell\Z$ for every $\alpha \in (1,\infty)$ (Theorem~\ref{thm:main}(1)).
    \item \textbf{Exact KKT recurrence and compact support:} For every finite $\ct > 0$ and $\alpha \in (1,\infty)$, the unique optimizer has finite support $\{-M,\dots,M\}\ell$ governed by an explicit scalar backward recurrence (Theorem~\ref{thm:main}(2)).
    \item \textbf{Closed-form support threshold:} We derive the exact threshold $\ct_1(\alpha)$ separating $3$-point and $5$-point optimal masks, including $\ct_1(2) = 2(10-\sqrt{7})/31$ (Proposition~\ref{prop:threshold}).
    \item \textbf{Asymptotics and cubic support law:} We prove subsequential convergence to the maximal-leakage integer optimizers~\cite{paakkonen2026integer} as $\alpha \to \infty$, connect the $\ct \to \infty$ limit rigorously in $H^1(\R)$ to the known Airy-squared minimizer~\cite{ernst2017minimizing,alghamdi2023schrodinger}, and establish the exact cubic support-radius law $M(\alpha,\ct) \sim \frac{4(1-2^{-1/\alpha})}{(\alpha-1)J(f_{\mathrm{Ai}})}\ct^3$ (Theorem~\ref{thm:asymp}).
\end{itemize}

\section{Problem Formulation and Main Results}

Let $X \in \{0, \ell\}$ ($\ell > 0$) be a binary secret and $Y = X + N$, where $N$ is a real-valued random variable independent of $X$ with distribution $P_N$ satisfying $\E[|N|] \le c$ ($c > 0$). For $\alpha \in (1, \infty)$, the maximal $\alpha$-leakage from $X$ to $Y$ is given by the order-$\alpha$ Sibson channel capacity~\cite{liao2019tunable}:
\begin{equation}
\label{eq:def_alpha_leak}
\cL_\alpha^{\max}(X \to Y) = \sup_{Q} \frac{\alpha}{\alpha - 1} \ln F_\alpha(Q, P_N) \quad \text{(nats)},
\end{equation}
where the supremum is over all priors $Q = (q_0, q_1)$ on $\{0, \ell\}$ and, with respect to any dominating measure $\lambda_0$ for $P_N$ and its shift $P_{N+\ell}$ having densities $f_0, f_1$,
\begin{equation}
\label{eq:F_alpha}
F_\alpha(Q, P_N) := \int_{\R} \left( q_0 f_0(y)^\alpha + q_1 f_1(y)^\alpha \right)^{1/\alpha} d\lambda_0(y).
\end{equation}
Although~\cite{liao2019tunable} establishes~\eqref{eq:def_alpha_leak}--\eqref{eq:F_alpha} for finite alphabets, the same representation extends to a binary input $X$ and general real-valued $Y = X + N$: approximating $Y$ by finite measurable quantizations, Sibson's order-$\alpha$ mutual information is monotone non-decreasing under partition refinement (by Minkowski's inequality) and lower semicontinuous, so passing to the supremum over finite partitions recovers~\eqref{eq:def_alpha_leak}--\eqref{eq:F_alpha}.

For any fixed $P_N$, the map $Q \mapsto F_\alpha(Q, P_N)$ is concave because $t \mapsto t^{1/\alpha}$ is concave for $\alpha > 1$. Moreover, by Minkowski's inequality, $P_N \mapsto F_\alpha(Q, P_N)$ is convex for every $Q$. If $P_N$ is even ($-N \stackrel{d}{=} N$), reflection symmetry gives $F_\alpha((q_0,q_1), P_N) = F_\alpha((q_1,q_0), P_N)$, so concavity implies that the uniform prior $Q^* = (\tfrac{1}{2}, \tfrac{1}{2})$ uniquely maximizes $F_\alpha(Q, P_N)$. Conversely, for any $P_N$, symmetrizing $\bar{P}_N = \frac{1}{2}(P_N + P_{-N})$ preserves $\E[|N|]$ and satisfies $\sup_Q F_\alpha(Q, \bar{P}_N) \le \sup_Q F_\alpha(Q, P_N)$. Thus, minimizing $\cL_\alpha^{\max}(X \to X+N)$ over $P_N$ with $\E[|N|] \le c$ is strictly equivalent to minimizing $F_\alpha((\tfrac{1}{2}, \tfrac{1}{2}), P_N)$.

Rescaling space by $\ell$, we set $\ell = 1$ and define the normalized budget $\ct := c/\ell > 0$. For a probability mass function (PMF) $p = (p_k)_{k \in \Z} \in \Delta(\Z)$, define
\begin{equation}
\label{eq:G_alpha}
G_\alpha(p) := 2^{-1/\alpha} \sum_{k \in \Z} \left( p_k^\alpha + p_{k-1}^\alpha \right)^{1/\alpha},
\end{equation}
and the optimal value function
\begin{equation}
\label{eq:V_alpha}
V_\alpha(\ct) := \inf \left\{ G_\alpha(p) : p \in \Delta(\Z),\; \sum_{k \in \Z} |k| p_k \le \ct \right\}.
\end{equation}
Let $q := \frac{\alpha}{\alpha - 1}$ be the H\"older conjugate of $\alpha$, and define the strictly decreasing bijection $\phi_\alpha : [0, \infty) \to (0, 1]$ by
\begin{equation}
\phi_\alpha(t) := \left(1 + t^\alpha\right)^{-1/q}.
\end{equation}

\begin{theorem}[Lattice Collapse, Recurrence, and Compact Support]
\label{thm:main}
Fix $\alpha \in (1, \infty)$ and $\ct = c/\ell > 0$.
\begin{enumerate}
    \item \emph{(Coset collapse and uniqueness)} Among all probability distributions $P_N$ on $\R$ with $\E[|N|] \le c$, the minimal value of $\cL_\alpha^{\max}(X \to X+N)$ is uniquely attained by a symmetric discrete distribution $P_N^*$ supported on $\ell\Z$ with PMF $p^* \in \Delta(\Z)$ ($p^*_{-k} = p^*_k$), achieving $\cL_\alpha^{\max} = q \ln V_\alpha(\ct)$.
    \item \emph{(Exact KKT recurrence)} The budget constraint is strictly active ($\sum |k| p^*_k = \ct$), and there exist unique multipliers $\lambda(\ct) > 0$ and $\mu(\ct) \in (1, 2^{1-1/\alpha}]$ such that the support of $p^*$ is the finite symmetric set $\{-M, \dots, M\}$, where $M = M(\alpha, \ct) \in \Z_{\ge 1}$ satisfies
    \begin{equation}
    \label{eq:support_bounds}
    M < \frac{\mu(\ct) - 2^{-1/\alpha}}{\lambda(\ct)} \le M + 1.
    \end{equation}
    Setting $u_k := \phi_\alpha(p^*_{k-1}/p^*_k) \in (0,1)$ for $1 \le k \le M$ and $u_{M+1} := 0$, the ratios satisfy the explicit backward recurrence
    \begin{equation}
    \label{eq:recurrence}
    u_k = 2^{1/\alpha}\big(\mu(\ct) - \lambda(\ct) k\big) - \big(1 - u_{k+1}^q\big)^{1/q},
    \end{equation}
    with boundary consistency $2(1 - u_1^q)^{1/q} = 2^{1/\alpha}\mu(\ct)$ and mass ratios $p^*_{k-1}/p^*_k = (u_k^{-q} - 1)^{1/\alpha}$.
\end{enumerate}
\end{theorem}

Let $a_1' \approx -1.01879297$ denote the first negative zero of the derivative $\mathrm{Ai}'$ of the Airy function, and let $f_{\mathrm{Ai}}(x) = g_{\mathrm{Ai}}(x)^2$ be the symmetric Airy-squared density normalized to $\int_\R f_{\mathrm{Ai}}(x)\,dx = \int_\R |x| f_{\mathrm{Ai}}(x)\,dx = 1$~\cite{ernst2017minimizing,alghamdi2023schrodinger}:
\begin{equation}
\label{eq:airy_density}
f_{\mathrm{Ai}}(x) := \frac{c_0}{2 I_0}\,\mathrm{Ai}\!\left(c_0 |x| + a_1'\right)^2,
\end{equation}
where $c_0 = \frac{2}{3}|a_1'|$ and $I_0 = |a_1'|\mathrm{Ai}(a_1')^2$. Its Fisher information evaluates to
\begin{equation}
\label{eq:J_Ai}
J(f_{\mathrm{Ai}}) := \int_{\R} \frac{f_{\mathrm{Ai}}'(x)^2}{f_{\mathrm{Ai}}(x)}\,dx = \frac{16}{27}\,|a_1'|^3 \approx 0.62663412.
\end{equation}

\begin{theorem}[Dual Asymptotics and Cubic Support Law]
\label{thm:asymp}
Let $p^*_{\alpha,\ct}$ be the unique optimal mask from Theorem~\ref{thm:main}.
\begin{enumerate}
    \item \emph{(Maximal-leakage limit)} For fixed $\ct > 0$, as $\alpha \to \infty$, $V_\alpha(\ct) \to V_\infty(\ct) := \min\{\sum_k \max(p_k, p_{k-1}) : \sum |k|p_k \le \ct\}$, and every limit point of $p^*_{\alpha,\ct}$ is an optimal maximal-leakage integer mask (i.e., a solution of the integer one-guess problem~\cite{paakkonen2026integer}).
    \item \emph{(High-privacy Airy-squared limit)} For fixed $\alpha \in (1, \infty)$, let $g_{\ct} \in H^1(\R)$ be the piecewise-linear interpolation of $(k/\ct, \sqrt{\ct\,p^*_{\alpha,\ct,k}})$. As $\ct \to \infty$, $g_{\ct} \to g_{\mathrm{Ai}}$ strongly in $H^1(\R)$, connecting to the Airy-squared minimizer of~\cite{ernst2017minimizing,alghamdi2023schrodinger}, and
    \begin{equation}
    \label{eq:airy_leakage}
    \lim_{\ct \to \infty} \ct^2\,\cL_\alpha^{\max}\!\big(X \to X + N^*_{\alpha,\ct}\big) = \frac{\alpha}{8}\,J(f_{\mathrm{Ai}}) \quad \text{(nats)}.
    \end{equation}
    \item \emph{(Exact $\ct^3$ support-radius law)} For every fixed $\alpha \in (1, \infty)$, the support radius $M(\alpha, \ct)$ satisfies
    \begin{equation}
    \label{eq:cubic_law}
    \lim_{\ct \to \infty} \frac{M(\alpha, \ct)}{\ct^3} = \frac{4\big(1 - 2^{-1/\alpha}\big)}{(\alpha - 1)\,J(f_{\mathrm{Ai}})}.
    \end{equation}
\end{enumerate}
\end{theorem}

\begin{remark}[The $\alpha = 1$ Endpoint]
The coset collapse onto $\ell\Z$ in Section~\ref{sec:coset} also applies at $\alpha = 1$ (Shannon mutual information), since mutual information is convex in $P_N$ and shift-invariant. Thus the $\alpha = 1$ optimizer is likewise a lattice law on $\ell\Z$; its support structure is not treated here.
\end{remark}

\section{Coset Collapse and Exact KKT Structure}
\label{sec:coset}

\subsection{Proof of Theorem~\ref{thm:main}(1): Coset Collapse and Uniqueness}

\begin{proof}
Rescale to $\ell = 1$ and let $N$ be any random variable on $\R$ with $\E[|N|] \le \ct$. Decompose $N = K + R$, where $K = \lfloor N \rfloor \in \Z$ and $R = N - \lfloor N \rfloor \in [0, 1)$. Let $\nu$ be the law of $R$ and let $p^{(r)}_k := \PP(K = k \mid R = r)$ be the conditional PMF on the coset $r + \Z$.

\emph{Step 1 (Coset disintegration):} Since $Y = X + N = (X + K) + R$ leaves the fractional part $R$ invariant, both the objective and the $L_1$ cost disintegrate linearly over $r \in [0, 1)$:
\begin{equation}
F_\alpha\big((\tfrac{1}{2},\tfrac{1}{2}), P_N\big) = \int_0^1 G_\alpha\big(p^{(r)}\big)\,\nu(dr),
\end{equation}
\begin{equation}
\E[|N|] = \int_0^1 C_r\big(p^{(r)}\big)\,\nu(dr), \quad C_r(p) := \sum_{k \in \Z} |k + r| p_k.
\end{equation}

\emph{Step 2 (Exact affinity of $C_r$ in $r$):} For every $r \in [0, 1)$, we have $k + r \ge 0$ for all $k \ge 0$ and $k + r \le 0$ for all $k \le -1$. Hence, for any $p \in \Delta(\Z)$,
\begin{align}
C_r(p) &= \sum_{k \ge 0} (k + r) p_k + \sum_{k \le -1} (-k - r) p_k \nonumber\\
&= (1 - r) C_0(p) + r C_1(p),
\end{align}
where $C_1(p) = \sum_{k \in \Z} |k+1| p_k = C_0(Sp)$ for the unit shift $(Sp)_k := p_{k-1}$.

\emph{Step 3 (Collapse onto $\Z$):} Since $C_r(p^{(r)})$ is a convex combination of $C_0(p^{(r)})$ and $C_0(Sp^{(r)})$, choosing $\tilde{p}^{(r)} \in \{p^{(r)}, Sp^{(r)}\}$ with smaller $C_0$-cost yields $C_0(\tilde{p}^{(r)}) \le C_r(p^{(r)})$, while shift invariance gives $G_\alpha(\tilde{p}^{(r)}) = G_\alpha(p^{(r)})$.

\emph{Step 4 (Mixing and symmetrization):} Define $\bar{p} := \int_0^1 \tilde{p}^{(r)}\,\nu(dr) \in \Delta(\Z)$ and $p^{\mathrm{sym}}_k := \frac{1}{2}(\bar{p}_k + \bar{p}_{-k})$. By Minkowski's inequality and reflection invariance of $G_\alpha$,
\begin{align}
G_\alpha(p^{\mathrm{sym}}) &\le G_\alpha(\bar{p}) \le \int_0^1 G_\alpha(\tilde{p}^{(r)})\,\nu(dr) \nonumber\\
&= F_\alpha\big((\tfrac{1}{2},\tfrac{1}{2}), P_N\big),
\end{align}
while $C_0(p^{\mathrm{sym}}) = C_0(\bar{p}) \le \E[|N|] \le \ct$.

\emph{Existence and uniqueness on $\Z$:} The feasible set $\{p \in \Delta(\Z) : C_0(p) \le \ct\}$ is tight by Markov's inequality, hence weakly compact by Prokhorov's theorem. Since $G_\alpha$ is weakly lower semicontinuous, a minimizer exists. Let $q \in \Delta(\Z)$ be any minimizer, and let $(Rq)_k := q_{-k}$ be its reflection. Since $R$ preserves both $G_\alpha$ and $C_0$, $p^* := \frac{1}{2}(q + Rq)$ is a symmetric minimizer, so by Section~\ref{sec:kkt} its support is a contiguous interval $\{-M, \dots, M\}$ with $p^*_0 = q_0 > 0$. For $\alpha \in (1,\infty)$, $(a,b) \mapsto (a^\alpha + b^\alpha)^{1/\alpha}$ is strictly convex off rays from the origin; hence equality in $G_\alpha(p^*) \le \frac{1}{2}G_\alpha(q) + \frac{1}{2}G_\alpha(Rq)$ forces $(q_k, q_{k-1})$ and $(q_{-k}, q_{1-k})$ to be collinear for every $k \in \Z$. Starting from $q_0 > 0$ and inducting outward over $k = 1, \dots, M$ (using $p^*_{k-1} > 0$) forces $q_k = q_{-k}$ for all $k \in \Z$, so every minimizer on $\Z$ is symmetric. Applying the same collinearity propagation from $k = 0$ to any two symmetric minimizers $p, \tilde{p}$ gives $p_k / p_0 = \tilde{p}_k / \tilde{p}_0$ for all $k$, hence $p = \tilde{p}$. Thus $p^*$ is the unique minimizer over all of $\Delta(\Z)$.

\emph{Strict optimality of $\Z$ over non-integer laws:} Suppose $P_N$ on $\R$ attains $V_\alpha(\ct)$ with $\E[|N|] \le \ct$. Then equality holds throughout Steps~1--4, so $G_\alpha(\bar{p}) = V_\alpha(\ct)$ with $C_0(\bar{p}) \le \ct$; by uniqueness on $\Z$, $\bar{p} = p^*$. Moreover, equality in the Minkowski mixture bound $G_\alpha(\bar{p}) \le \int_0^1 G_\alpha(\tilde{p}^{(r)})\,\nu(dr)$ requires that, for each $k \in \Z$, the pair $(\tilde{p}^{(r)}_k, \tilde{p}^{(r)}_{k-1})$ be a nonnegative scalar multiple $\tau_k(r)(p^*_k, p^*_{k-1})$ for $\nu$-a.e.\ $r$. For $|k| > M$, $p^*_k = 0$ forces $\tilde{p}^{(r)}_k = 0$ a.e.; for $k \in \{-M+1, \dots, M\}$, contiguity gives $p^*_{k-1} > 0$, so matching the $(k-1)$-th coordinate yields $\tau_k(r) = \tau_{k-1}(r) =: \tau(r)$ for all such $k$. Summing over $k$ gives $\tau(r) = 1$, hence $\tilde{p}^{(r)} = p^*$ for $\nu$-a.e.\ $r$, and therefore $p^{(r)} \in \{p^*, S^{-1}p^*\}$ for $\nu$-a.e.\ $r$. Because $p^*$ is symmetric with $p^*_0 > 0$,
\begin{equation}
C_0(Sp^*) - C_0(p^*) = \sum_{k \ge 0} p^*_k - \sum_{k \le -1} p^*_k = p^*_0 > 0,
\end{equation}
and symmetrically $C_0(S^{-1}p^*) - C_0(p^*) = p^*_0 > 0$. By Step~2, $C_r(p^{(r)}) \ge C_0(p^*) + \min(r, 1-r)\,p^*_0$ for $\nu$-a.e.\ $r$. Integrating over $r \in [0, 1)$ gives
\begin{equation}
\ct \ge \E[|N|] \ge C_0(p^*) + p^*_0 \int_0^1 \min(r, 1-r)\,\nu(dr).
\end{equation}
Since $V_\alpha$ is strictly decreasing on $(0, \infty)$ (Section~\ref{sec:kkt}), attaining $V_\alpha(\ct)$ forces $C_0(p^*) = \ct$, whence $\int_0^1 \min(r, 1-r)\,\nu(dr) = 0$ and $R = 0$ almost surely.
\end{proof}

\subsection{Proof of Theorem~\ref{thm:main}(2): Strict Positivity of $\lambda$ and KKT Recurrence}
\label{sec:kkt}

\begin{proof}
Since $G_\alpha$ is convex and $C_0(p)$ is linear in $p$, the optimal value function $V_\alpha(\ct)$ in~\eqref{eq:V_alpha} is convex and non-increasing on $(0, \infty)$. Moreover, $V_\alpha(\ct) > 1$ for every $\ct > 0$ (equality $G_\alpha(p) = 1$ requires $p_k = p_{k-1}$ for all $k$, impossible in $\Delta(\Z)$), while $\lim_{\ct\to\infty} V_\alpha(\ct) = 1$ (e.g., via uniform masks on $\{-M,\dots,M\}$). If the right derivative vanished at some $\ct_0 > 0$, convexity and monotonicity would force $V_\alpha(\ct) = V_\alpha(\ct_0) > 1$ for all $\ct \ge \ct_0$, a contradiction. Thus $V'_{\alpha,-}(\ct) \le V'_{\alpha,+}(\ct) < 0$ everywhere on $(0,\infty)$, so $V_\alpha$ is strictly decreasing, every optimal Lagrange multiplier satisfies
\begin{equation}
\label{eq:lambda_subdiff}
\lambda(\ct) \in \big[-V'_{\alpha,+}(\ct),\; -V'_{\alpha,-}(\ct)\big] \subset (0, \infty),
\end{equation}
and the budget constraint $C_0(p^*) = \ct$ is strictly active.

The minimization~\eqref{eq:V_alpha} over $\Delta(\Z) \subset \ell^1(\Z)$ is convex and admits a strictly feasible point (the point mass at $k = 0$ has $C_0(p) = 0 < \ct$), so Slater's condition holds, strong duality obtains, and the KKT conditions for the Lagrangian $G_\alpha(p) + \lambda \sum |k| p_k - \mu \sum p_k$ on $p_k \ge 0$ are necessary and sufficient. For any $k \in \Z$ with $p^*_k > 0$, differentiating with respect to $p_k$ gives the stationarity equation
\begin{equation}
\label{eq:kkt_active}
2^{-1/\alpha}\!\left[\phi_\alpha\!\left(\frac{p^*_{k-1}}{p^*_k}\right) + \phi_\alpha\!\left(\frac{p^*_{k+1}}{p^*_k}\right)\right] = \mu - \lambda |k|.
\end{equation}
Since $\phi_\alpha > 0$ everywhere and $\lambda > 0$, the right-hand side of~\eqref{eq:kkt_active} becomes negative for $|k| > \mu/\lambda$, immediately forcing $\mathrm{supp}(p^*)$ to be finite. Furthermore, $\mathrm{supp}(p^*)$ is a contiguous interval $\{-M,\dots,M\}$: if a gap occurred at some $k$ with $p^*_k = 0$ between positive masses, the directional derivative $\frac{\partial G_\alpha}{\partial p_k}\big|_{0^+} = 0$ (as $\alpha > 1$), violating the KKT inequality $\frac{\partial G_\alpha}{\partial p_k}\big|_{0^+} \ge \mu - \lambda|k|$ whenever $\mu - \lambda|k| > 0$.

At the first exterior point $k = M + 1$ ($p^*_M > 0$, $p^*_{M+1} = p^*_{M+2} = 0$), the term $(p_{M+1}^\alpha + (p^*_M)^\alpha)^{1/\alpha}$ has zero right derivative at $p_{M+1} = 0^+$ (since $\alpha > 1$), whereas $(0 + p_{M+1}^\alpha)^{1/\alpha} = p_{M+1}$ has derivative $1$. Thus $\frac{\partial G_\alpha}{\partial p_{M+1}}\big|_{0^+} = 2^{-1/\alpha}$, giving $2^{-1/\alpha} \ge \mu - \lambda(M+1)$. At $k = M$, $p^*_{M+1} = 0$ gives $\phi_\alpha(0) = 1$, so~\eqref{eq:kkt_active} reads $2^{-1/\alpha}(u_M + 1) = \mu - \lambda M$. Since $u_M \in (0, 1)$, this yields~\eqref{eq:support_bounds}.

Finally, note the elementary identity $\phi_\alpha(t)^q + \phi_\alpha(1/t)^q = 1$. Setting $u_k := \phi_\alpha(p^*_{k-1}/p^*_k)$ for $1 \le k \le M$ yields $\phi_\alpha(p^*_{k+1}/p^*_k) = (1 - u_{k+1}^q)^{1/q}$ (with $u_{M+1} := 0$). Substituting into~\eqref{eq:kkt_active} produces~\eqref{eq:recurrence}, while $k = 0$ and symmetry $p^*_{-1} = p^*_1$ give $2(1 - u_1^q)^{1/q} = 2^{1/\alpha}\mu$. Inverting $\phi_\alpha$ recovers $p^*_{k-1}/p^*_k = (u_k^{-q} - 1)^{1/\alpha}$.
\end{proof}

\begin{remark}[Trigonometric Specialization at $\alpha = 2$]
When $\alpha = 2$ ($q = 2$), writing $u_k = \cos\theta_k$ with $\theta_k \in (0, \frac{\pi}{2})$ turns~\eqref{eq:recurrence} into the trigonometric recurrence $\cos\theta_k + \sin\theta_{k+1} = \sqrt{2}(\mu - \lambda k)$ with $p^*_{k-1}/p^*_k = \tan\theta_k$.
\end{remark}

\begin{proposition}[Exact $M = 1 \to 2$ Support Threshold]
\label{prop:threshold}
For $\alpha \in (1, \infty)$, the optimal mask is the symmetric $3$-point mask $p^*_0 = 1 - \ct$, $p^*_{\pm 1} = \ct/2$ if and only if $\ct \le \ct_1(\alpha)$, where $\ct_1(\alpha) \in (0, \frac{2}{3})$ is the unique solution to
\begin{equation}
\phi_\alpha(1/t_1) - \phi_\alpha(t_1) = \frac{1}{2}, \qquad t_1 := \frac{2(1 - \ct_1)}{\ct_1}.
\end{equation}
In particular, $\ct_1(2) = \frac{2(10 - \sqrt{7})}{31} \approx 0.474468$, $\lim_{\alpha\to\infty}\ct_1(\alpha) = \frac{2}{3}$, and $\ct_1(\alpha) \sim 2 \cdot 2^{-1/(\alpha-1)} \to 0$ as $\alpha \to 1^+$.
\end{proposition}

\begin{proof}
For $M = 1$, $t_1 = p^*_0/p^*_1 = 2(1-\ct)/\ct$. Solving~\eqref{eq:kkt_active} at $k = 0, 1$ gives $2^{1/\alpha}\mu = 2\phi_\alpha(1/t_1)$ and $2^{1/\alpha}(\mu - \lambda) = \phi_\alpha(t_1) + 1$. Substituting into the $k = 2$ KKT condition $\mu - 2\lambda \le 2^{-1/\alpha}$ simplifies directly to $\phi_\alpha(1/t_1) - \phi_\alpha(t_1) \ge \frac{1}{2}$. At $\alpha = 2$, $\sqrt{1 - u^2} - u = \frac{1}{2}$ yields $t_1 = (4+\sqrt{7})/3$ and $\ct_1(2) = 2(10-\sqrt{7})/31$.
\end{proof}

\section{Asymptotic Limits and the $\ct^3$ Support Law}

\subsection{Proof of Theorem~\ref{thm:asymp}(1): The $\alpha \to \infty$ Limit}

\begin{proof}
For all $a, b \ge 0$ and $\alpha > 1$, $2^{-1/\alpha}\max(a,b) \le 2^{-1/\alpha}(a^\alpha + b^\alpha)^{1/\alpha} \le \max(a,b)$. Summing over $k \in \Z$ gives $2^{-1/\alpha} G_\infty(p) \le G_\alpha(p) \le G_\infty(p)$ uniformly over $\Delta(\Z)$, where $G_\infty(p) := \sum_k \max(p_k, p_{k-1})$. Since $G_\infty(p) \le 2$, $G_\alpha \to G_\infty$ uniformly on the weakly compact feasible set $\{p \in \Delta(\Z) : C_0(p) \le \ct\}$. Thus $V_\alpha(\ct) \to V_\infty(\ct)$ and every weak cluster point of $p^*_{\alpha,\ct}$ minimizes $G_\infty$.
\end{proof}

\subsection{Proof of Theorem~\ref{thm:asymp}(2): $H^1(\R)$ Convergence to $f_{\mathrm{Ai}}$}

\begin{proof}
By Ernst~\cite{ernst2017minimizing} and Alghamdi et al.~\cite[Thm.~2]{alghamdi2023schrodinger}, $g_{\mathrm{Ai}} = \sqrt{f_{\mathrm{Ai}}}$ in~\eqref{eq:airy_density} is the unique nonnegative minimizer of $\int_\R g'(x)^2\,dx$ subject to $\|g\|_{L^2} = 1$ and $\int_\R |x| g(x)^2\,dx \le 1$, whose Fisher information evaluates to $J(f_{\mathrm{Ai}}) = 4\int_\R g_{\mathrm{Ai}}'(x)^2\,dx = \frac{16}{27}|a_1'|^3$.

\emph{Exact discrete Dirichlet representation:} For any $p \in \Delta(\Z)$, set $\delta_k := (\sqrt{p_k} - \sqrt{p_{k-1}})/(\sqrt{p_k} + \sqrt{p_{k-1}}) \in [-1, 1]$ (with $0/0 := 0$). Factoring out $(\sqrt{p_k} + \sqrt{p_{k-1}})^2$ from each summand yields the exact identity
\begin{equation}
\label{eq:exact_excess}
G_\alpha(p) - 1 = \sum_{k \in \Z} h_\alpha(\delta_k)\,\big(\sqrt{p_k} - \sqrt{p_{k-1}}\big)^2,
\end{equation}
where $h_\alpha(\delta) := \frac{1}{4\delta^2}\!\left[\left(\frac{(1+\delta)^{2\alpha} + (1-\delta)^{2\alpha}}{2}\right)^{1/\alpha} - (1 + \delta^2)\right]$. For every $\alpha \in (1,\infty)$, $h_\alpha$ is continuous and strictly positive on $[-1, 1]$, with $h_\alpha(0) = \frac{\alpha - 1}{2}$, $h_\alpha(1) = 2^{-1/\alpha} - \frac{1}{2} > 0$, and $c_\alpha := \inf_{\delta \in [-1,1]} h_\alpha(\delta) > 0$.

\emph{Upper bound:} Fix $\varepsilon \in (0, 1)$ and let $f_\varepsilon(x) := (1-\varepsilon)^{-1} f_{\mathrm{Ai}}(x/(1-\varepsilon))$, so $\int |x| f_\varepsilon(x)\,dx = 1 - \varepsilon$. Discretizing $p^{(\ct)}_k \propto f_\varepsilon(k/\ct)$ yields a PMF with $C_0(p^{(\ct)}) = (1-\varepsilon)\ct + O(1) \le \ct$ for all sufficiently large $\ct$. By smoothness and super-exponential decay of $f_\varepsilon$, $\delta_k = O(\ct^{-1})$ on compact sets and tail contributions vanish faster than any power of $\ct$, giving
\begin{equation}
\limsup_{\ct\to\infty} \ct^2\big(V_\alpha(\ct) - 1\big) \le \frac{\alpha - 1}{8(1-\varepsilon)^2}\,J(f_{\mathrm{Ai}}).
\end{equation}
Letting $\varepsilon \to 0^+$ yields $\limsup_{\ct\to\infty} \ct^2(V_\alpha(\ct)-1) \le A_\alpha := \frac{\alpha - 1}{8} J(f_{\mathrm{Ai}})$.

\emph{Piecewise-linear embedding and lower bound:} Let $g_{\ct} \in H^1(\R)$ be the piecewise-linear interpolation of $(x_k, \sqrt{\ct\,p^*_{\alpha,\ct,k}})$ with $x_k = k/\ct$. Its $H^1$ seminorm satisfies
\begin{align}
\int_\R g_{\ct}'(x)^2\,dx &= \ct^2 \sum_{k\in\Z} \big(\sqrt{p^*_{\alpha,\ct,k}} - \sqrt{p^*_{\alpha,\ct,k-1}}\big)^2 \nonumber\\
&\le \frac{\ct^2}{c_\alpha}\big(V_\alpha(\ct)-1\big) \le C
\end{align}
uniformly for all large $\ct$. Direct integration on each $[x_{k-1}, x_k]$ gives $\|g_{\ct}\|_{L^2}^2 = 1 - O(\ct^{-2})$ and $\int |x| g_{\ct}(x)^2\,dx \le 1 + O(\ct^{-1})$. By Rellich--Kondrachov compactness and first-moment tightness, any subsequence has a further subsequence converging weakly in $H^1(\R)$, strongly in $L^2(\R)$, and uniformly on compact subsets of $\R$ to some $g \in H^1(\R)$ with $g \ge 0$, $\|g\|_{L^2} = 1$, and $\int |x| g(x)^2\,dx \le 1$.

Fix $\eta > 0$ and $L > 0$, and let $U_{\eta, L} := \{x \in [-L, L] : g(x) > \eta\}$. By Cauchy--Schwarz, $|g_{\ct}(x_k) - g_{\ct}(x_{k-1})| \le \sqrt{C}\,\ct^{-1/2}$. By uniform convergence on $[-L, L]$, $g_{\ct}(x_k) \ge \eta/2$ on $U_{\eta,L}$ for all large $\ct$, forcing $|\delta_k| \le \eta^{-1}\sqrt{C}\,\ct^{-1/2} \to 0$ uniformly on $U_{\eta,L}$. Hence $h_\alpha(\delta_k) \to \frac{\alpha-1}{2}$ uniformly on $U_{\eta,L}$. Splitting~\eqref{eq:exact_excess} over $U_{\eta,L}$ and its complement $U_{\eta,L}^c$ with $h_\alpha \ge c_\alpha > 0$ yields
\begin{align}
\label{eq:energy_split}
\ct^2\big(V_\alpha(\ct)-1\big) &\ge \big(\tfrac{\alpha-1}{2} - o(1)\big)\int_{U_{\eta,L}} g_{\ct}'(x)^2\,dx \nonumber\\
&\quad + c_\alpha \int_{U_{\eta,L}^c} g_{\ct}'(x)^2\,dx.
\end{align}
Dropping the nonnegative second term and applying weak lower semicontinuity of the $H^1$ seminorm on $U_{\eta,L}$, then letting $L \to \infty$ and $\eta \to 0^+$ (using $g' = 0$ a.e.\ on $\{g=0\}$), gives
\begin{equation}
\liminf_{\ct\to\infty} \ct^2\big(V_\alpha(\ct)-1\big) \ge \frac{\alpha-1}{2}\int_\R g'(x)^2\,dx \ge A_\alpha.
\end{equation}
Matching the upper bound forces $g = g_{\mathrm{Ai}}$ by uniqueness of the Airy-squared minimizer~\cite[Thm.~2]{alghamdi2023schrodinger}. Moreover, taking $\limsup_{\ct\to\infty}$ in~\eqref{eq:energy_split} with $\lim_{\ct\to\infty}\ct^2(V_\alpha(\ct)-1) = \frac{\alpha-1}{2}\int_\R g_{\mathrm{Ai}}'^2$ and $\liminf_{\ct\to\infty}\int_{U_{\eta,L}} g_{\ct}'^2 \ge \int_{U_{\eta,L}} g_{\mathrm{Ai}}'^2$ yields
\begin{equation}
c_\alpha \limsup_{\ct\to\infty} \int_{U_{\eta,L}^c} g_{\ct}'(x)^2\,dx \le \frac{\alpha-1}{2}\int_{U_{\eta,L}^c} g_{\mathrm{Ai}}'(x)^2\,dx,
\end{equation}
and $\limsup_{\ct\to\infty}\int_{U_{\eta,L}} g_{\ct}'(x)^2\,dx \le \int_\R g_{\mathrm{Ai}}'(x)^2\,dx$. Adding both bounds and letting $L \to \infty$, $\eta \to 0^+$ gives $\limsup_{\ct\to\infty}\|g_{\ct}'\|_{L^2}^2 \le \|g_{\mathrm{Ai}}'\|_{L^2}^2$, establishing strong $H^1(\R)$ convergence $g_{\ct} \to g_{\mathrm{Ai}}$ along the full family. Finally, $\cL_\alpha^{\max} = q \ln V_\alpha(\ct) = \frac{\alpha}{\alpha-1}(V_\alpha(\ct)-1) + O(\ct^{-4})$ gives~\eqref{eq:airy_leakage}.
\end{proof}

\begin{figure*}[t]
\centering
\includegraphics[width=\textwidth]{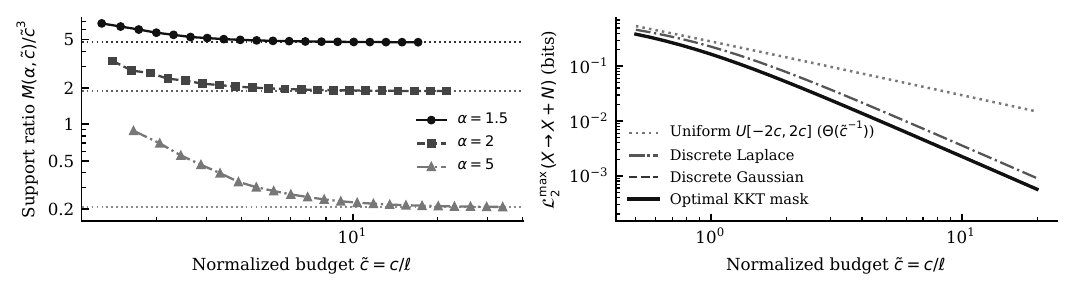}
\caption{Left: Verification of the cubic support-radius law~\eqref{eq:cubic_law} (dotted lines show exact theoretical limits). Right: Maximal $2$-leakage in bits versus $\ct$ for the optimal KKT mask compared against discrete Gaussian, discrete Laplace, and continuous Uniform $U[-2c, 2c]$ ($\Theta(\ct^{-1})$).}
\label{fig:scaling}
\end{figure*}

\subsection{Proof of Theorem~\ref{thm:asymp}(3): Exact $\ct^3$ Support-Radius Law}

\begin{proof}
From Theorem~\ref{thm:asymp}(2), $V_\alpha(\ct) - 1 = A_\alpha \ct^{-2} + o(\ct^{-2})$ with $A_\alpha = \frac{\alpha-1}{8}J(f_{\mathrm{Ai}})$. Because $V_\alpha$ is convex and $-\lambda(\ct) \in \partial V_\alpha(\ct)$ by~\eqref{eq:lambda_subdiff}, for any fixed $\theta \in (0, 1)$,
\begin{equation}
\frac{V_\alpha(\ct) - V_\alpha((1+\theta)\ct)}{\theta\ct} \le \lambda(\ct) \le \frac{V_\alpha((1-\theta)\ct) - V_\alpha(\ct)}{\theta\ct}.
\end{equation}
Multiplying by $\ct^3$ and taking $\liminf$ and $\limsup$ as $\ct \to \infty$ gives
\begin{align}
\frac{A_\alpha}{\theta}\!\big(1 - (1+\theta)^{-2}\big) &\le \liminf_{\ct\to\infty} \ct^3\lambda(\ct) \le \limsup_{\ct\to\infty} \ct^3\lambda(\ct) \nonumber\\
&\le \frac{A_\alpha}{\theta}\!\big((1-\theta)^{-2} - 1\big).
\end{align}
Letting $\theta \to 0^+$ squeezes both bounds to $2A_\alpha$, yielding
\begin{equation}
\label{eq:lambda_asymp}
\lim_{\ct\to\infty} \ct^3 \lambda(\ct) = 2A_\alpha = \frac{\alpha - 1}{4}\,J(f_{\mathrm{Ai}}).
\end{equation}

Next, multiply the KKT equation $\frac{\partial G_\alpha}{\partial p_k}(p^*) = \mu(\ct) - \lambda(\ct)|k|$ by $p^*_k$ and sum over $k \in \mathrm{supp}(p^*)$. Since $G_\alpha(p)$ is positively homogeneous of degree $1$ in $p$, Euler's homogeneous function theorem gives $\sum_k p^*_k \frac{\partial G_\alpha}{\partial p_k}(p^*) = G_\alpha(p^*) = V_\alpha(\ct)$. Using $\sum p^*_k = 1$ and $\sum |k| p^*_k = \ct$, we obtain the exact identity
\begin{equation}
\label{eq:euler_mu}
\mu(\ct) = V_\alpha(\ct) + \ct\,\lambda(\ct) = 1 + \frac{3A_\alpha}{\ct^2} + o(\ct^{-2}) \longrightarrow 1.
\end{equation}
Substituting~\eqref{eq:lambda_asymp} and~\eqref{eq:euler_mu} into the support bounds~\eqref{eq:support_bounds} immediately establishes~\eqref{eq:cubic_law}.
\end{proof}

\section{Numerical Verification and Discussion}

The backward recurrence~\eqref{eq:recurrence} yields an exact, one-dimensional root-finding solver: for any $\lambda > 0$, the residual $2^{1/\alpha}\mu - 2(1 - u_1(\mu)^q)^{1/q}$ is strictly monotone in $\mu$, determining $p^*$ to machine precision. Cross-checking against unconstrained convex optimization (SLSQP with padded tails) at $\alpha = 2$, $\ct = 0.9549$ confirms objective agreement to $8.0 \times 10^{-15}$, Euler identity~\eqref{eq:euler_mu} to $1.8 \times 10^{-15}$, and exact zero tail mass ($\le 1.3 \times 10^{-15}$) beyond $M = 4$. Bisection also matches the exact threshold $\ct_1(2) = \frac{2(10-\sqrt{7})}{31}$ to $5.6 \times 10^{-17}$.

\begin{figure}[t]
\centering
\includegraphics[width=\columnwidth]{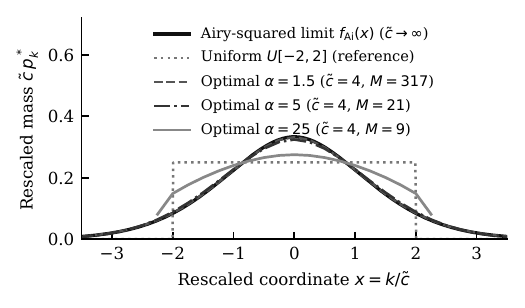}
\caption{Rescaled optimal masks $\ct\,p^*_k$ at $\ct = 4$ for $\alpha = 1.5, 5, 25$ ($M = 317, 21, 9$) alongside $f_{\mathrm{Ai}}(x)$ and the reference $U[-2, 2]$. As $\alpha$ grows, the optimal integer masks become flatter and more compactly supported.}
\label{fig:deformation}
\end{figure}

Fig.~\ref{fig:scaling} (left) and Table~\ref{tab:asymp} confirm convergence of $\ct^2(V_\alpha-1)$, $\ct^3\lambda$, and $M/\ct^3$ to the exact limits in Theorem~\ref{thm:asymp}. Fig.~\ref{fig:scaling} (right) highlights the operational gap at $\alpha = 2$: continuous uniform noise $U[-2c, 2c]$ (optimal for continuous secrets at $\alpha = \infty$~\cite{paakkonen2027hartley}, though generally suboptimal for binary secrets at $\alpha = \infty$) incurs $\Theta(\ct^{-1})$ leakage due to its hard edges, whereas the optimal KKT mask achieves $\Theta(\ct^{-2})$ leakage and strictly outperforms both discrete Laplace ($+59.6\%$ asymptotic Fisher penalty) and discrete Gaussian ($+1.6\%$ penalty). Fig.~\ref{fig:deformation} illustrates how the optimal mask at $\ct = 4$ becomes flatter and contracts sharply in support radius ($M = 317 \to 21 \to 9$) as $\alpha$ increases, approaching the set of maximal-leakage-optimal integer masks~\cite{paakkonen2026integer}.

\begin{table}[t]
\centering
\caption{Numerical Verification at $\lambda = 10^{-5}$ Against Theorem~\ref{thm:asymp} (Num./Th.)}
\label{tab:asymp}
\setlength{\tabcolsep}{3.5pt}
\footnotesize
\begin{tabular}{@{}cccccc@{}}
\toprule
$\alpha$ & $\ct$ & $M$ & $\ct^2(V_\alpha{-}1)$ & $\ct^3\lambda$ & $M/\ct^3$ \\
\midrule
$1.5$ & $19.85$ & $37033$ & $0.03914/0.03916$ & $0.07823/0.07833$ & $4.734/4.724$ \\
$2.0$ & $25.01$ & $29326$ & $0.07829/0.07833$ & $0.15649/0.15666$ & $1.874/1.870$ \\
$5.0$ & $39.69$ & $13004$ & $0.31302/0.31332$ & $0.62546/0.62663$ & $0.208/0.207$ \\
\bottomrule
\end{tabular}
\end{table}

\emph{Outlook:} Three natural extensions are: (i) $L_p$ budgets $\E[|N|^p] \le c^p$ ($p > 1$), where half-integer cosets can beat integer cosets and we conjecture $M = \Theta(\ct^{1+2/p})$; (ii) prior-aware Arimoto $\alpha$-leakage for biased binary secrets; and (iii) continuous $X \in [0, \ell]$, where we conjecture $Q^*$ transitions from two mass points to multi-point priors as $\ell/c$ grows.

\clearpage

\section*{Acknowledgment}
The author used AI-based tools (Grok, Grok Bot, and Gemini Neon) for assistance with drafting and checking proofs (Sections~III and~IV, Theorems~1 and~2), drafting numerical verification and plotting code (Section~V and Figs.~1--2), literature search, and language editing. The author remains fully responsible for the accuracy of all statements, proofs, and numerical results.

\end{document}